\pdfoutput=1
\documentclass[sigconf]{acmart}
\setcopyright{none}
\renewcommand\footnotetextcopyrightpermission[1]{}
\usepackage{array}

\DeclareUrlCommand\code{\urlstyle{tt}}
\newcommand{\answer}[2]{\par\smallskip\noindent\fbox{\parbox{\dimexpr\linewidth-2\fboxsep-2\fboxrule\relax}{\textbf{Answer to RQ#1:} #2}}\par\smallskip}

\begin{document}

\title{Keep Me Updated: An Empirical Study of Third-Party Dependencies in Unity Games}
\author{Chenye Ni}
\affiliation{\institution{The University of Auckland}\city{Auckland}\country{New Zealand}}
\author{Jens Dietrich}
\affiliation{\institution{Victoria University of Wellington}\city{Wellington}\country{New Zealand}}
\author{Elliott Wen}
\affiliation{\institution{The University of Auckland}\city{Auckland}\country{New Zealand}}

\begin{abstract}
Games built with Unity depend heavily on third-party code for functionality such as advertising, payments, and multiplayer, yet little is known about how these dependencies evolve after they are incorporated into shipped games or what security flaws they expose. We present the first large-scale study of third-party dependencies in Unity games. A key challenge is that these dependencies span multiple ecosystems, including Unity packages, C\# libraries, Android libraries, and C/C++ libraries, and a dependency from one ecosystem can itself bring in dependencies from another. To enable this study, we develop GameBOM, which reconstructs the complete dependency tree of a shipped game across these four ecosystems and tests the game's own compiled code to determine whether known and previously unannounced security flaws remain present.
We apply GameBOM to 196,777 versions of 40,000 Unity games on Google Play. We find that dependencies are typically about two years behind their newest releases and that 79.3\% of games are affected by at least one security flaw already fixed in a newer release. 
We also uncover 170 security flaws in Unity packages that have already been fixed but were never announced in a security advisory. In a case study on a multiplayer game, one of them allows a player to crash another player's game with a single message. These silent fixes affect 33.7\% of the games, leaving developers with little indication that an update is security-critical.
Even after developers update all direct dependencies, vulnerable transitive dependencies can remain in the dependency chain because their versions are controlled by upstream packages and only 45.9\% of the affected cases are fixed.
Our findings show that keeping Unity games secure cannot be treated solely as a responsibility of game developers. Security fixes must also propagate through the package ecosystem: Unity and other package publishers need to disclose security fixes and keep the dependencies bundled with or required by their packages up to date.

\end{abstract}



\maketitle
\pagestyle{plain}

\begin{figure*}[t]
  \centering
  \includegraphics[width=\textwidth]{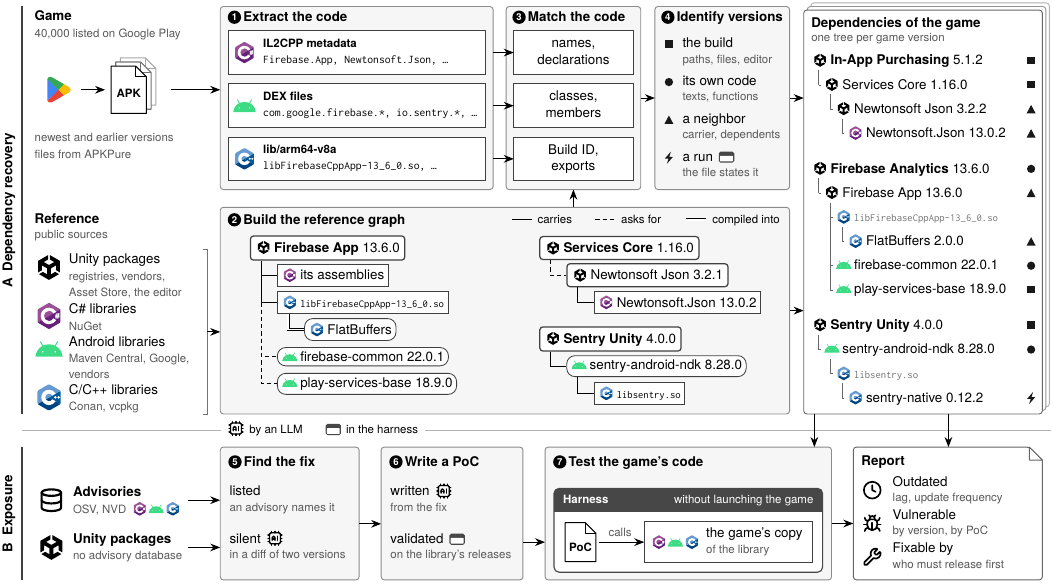}
  \caption{Overview of GameBOM.}
  \label{fig:overview}
  \vspace{-7pt}
\end{figure*}

\section{Introduction}
\label{sec:intro}

Most Unity games rely on third-party code to provide functionality such as advertising, payments, authentication, and multiplayer.
These dependencies typically come from Unity's registry, the Asset Store, or SDK vendors, and can themselves introduce further dependencies.
As a result, a shipped game contains not only the developer's own code, but also a substantial amount of third-party code that runs with the game's privileges on players' devices.

Third-party code is known to fall behind.
Research shows that projects in package ecosystems such as npm and Maven retain outdated and vulnerable dependencies~\cite{decan2018impact,kula2018developers}, while mobile apps continue to ship outdated libraries~\cite{derr2017keep,salza2018developers}, often long after security fixes have been released~\cite{backes2016reliable}.
The same problem has been observed for native libraries~\cite{almanee2021too,zhang2026iceberg} and embedded JavaScript engines~\cite{wen2024keep}.
Unity games, however, remain a blind spot for three reasons.

First, their dependencies span multiple ecosystems.
A Unity package can bring in C\# libraries, Java libraries, and native libraries that themselves contain C/C++ libraries.
The dependencies of a game therefore form one tree across four ecosystems, while prior studies have largely examined each ecosystem in isolation.
Second, Unity's use of C\# runtime IL2CPP makes these dependencies difficult to recover from a shipped game.
IL2CPP translates C\# code into C++ and compiles it into a single native library~\cite{unityil2cpp}, so conventional tools for identifying managed-code dependencies cannot be applied directly.
Third, public vulnerability databases do not cover Unity packages.
Security flaws in these packages are generally fixed in newer releases without being announced as security fixes.
Developers receive little indication that such updates are security-critical, and tools that rely on public advisories cannot identify these flaws.

In this paper, we conduct a large-scale study of third-party dependencies in Unity games on Android.
We ask what dependencies these games contain and how they enter a game (RQ1), how outdated they are (RQ2), whether games update them over time (RQ3), to what extent games are affected by their security flaws (RQ4), and whether developers can remove these flaws by updating their dependencies (RQ5).

To answer these questions, we build GameBOM, shown in \mbox{Figure~\ref{fig:overview}}.
Given a game's APK, GameBOM extracts the C\# declarations retained by IL2CPP, the Java classes in the DEX files, and the native libraries.
It then compares this code with a cross-ecosystem dependency graph database built from known releases of Unity packages, C\# libraries, Java libraries, and C/C++ libraries.
The graph records both the available releases of each dependency and the relationships between them, including which releases depend on or contain others.
Using this graph, GameBOM identifies the dependencies present in the game and reconstructs how they are connected across ecosystems.
It then determines the version of each dependency using evidence preserved in the shipped game, from version information recorded by the build to the compiled code itself.
GameBOM collects both security fixes listed in public advisories and unannounced fixes in Unity packages, which a language model identifies from differences between consecutive releases.
For each fix, a language model generates a proof of concept (PoC), and a harness runs the PoC against the game's own compiled code, without launching the game, to determine whether the flaw remains~present.

We apply GameBOM to 196,777 versions of 40,000 Unity games on Google Play and make the following findings.
\begin{itemize}
  \item Games ship old dependencies and rarely update them.
  When a game is released, its dependencies are a median of 902 days old and 709 days behind their newest releases.
  Among dependencies that remain in a game across multiple versions, 68.4\% are never updated, even though the game itself releases a new version every 91 days at the median.

  \item Most games contain security flaws in their dependencies, including flaws whose fixes are never announced.
  Of the 40,000 games, 79.3\% are affected by at least one flaw.
  In Unity packages, GameBOM identifies 170 security fixes that are absent from public advisories, and only 3 are described as security fixes in package change logs.
  These unannounced fixes affect 33.7\% of the games, leaving developers with little indication that the corresponding updates are security-critical.
  In a case study on a multiplayer game from Google Play, the flaw behind one of these fixes allows a player to crash another player's game with a single message.

\item Many flaws cannot be fixed by the game developer alone.
A game contains a median of 111 dependencies, but only 16 are added directly by its developer.
The others are brought in by these dependencies, so the developer cannot choose their versions directly.
As a result, updating every direct dependency to its newest release fixes only 45.9\% of the affected cases, and only 13.5\% of affected games become free of all identified flaws.
The remaining flaws require the packages higher in the dependency chain to update the vulnerable dependencies they bring in.
\end{itemize}

To the best of our knowledge, this is the first study of third-party dependencies in games built with a game engine.
To support future research, we make GameBOM and our data publicly available.

\section{Background}
\label{sec:background}

\paragraph{Unity games.}
A Unity game is written in C\#.
Unity offers two ways to turn this code into machine code that a device can run~\cite{unitybackends}.
The first, Mono, compiles the code on the device while the game runs.
The second, IL2CPP, compiles it in advance, before the game is released.
On Android, only IL2CPP supports 64-bit devices~\cite{unitybackends}, and Google Play requires apps to support them~\cite{google64bit}, so Unity games on Google Play are built with IL2CPP.
IL2CPP first translates all the C\# code in a game into C++ code and then compiles the C++ code into one native library (\texttt{libil2cpp.so})~\cite{unityil2cpp}.
A game also needs the names used in its C\# code when it runs, because the reflection feature of C\# finds code by its name.
IL2CPP therefore keeps these names in a separate metadata file (\texttt{global-metadata.dat}), which is shipped with the game~\cite{zuo2022playing}.
This file lists the name of every assembly (the unit in which C\# code is compiled and distributed) and the names of the types, methods, and fields it declares.

\paragraph{Unity packages.}
Developers of Unity games typically add third-party code to a project as packages, which come in two formats~\cite{unitypackagetypes}.
One is the format of the Unity Package Manager (UPM), a tool of the Unity editor.
The package manager downloads a UPM package from a registry and installs it in the project.
Unity publishes its packages in its own registry, and other publishers use third-party registries such as OpenUPM.
The other format is the asset package, an archive (\code{.unitypackage}) whose files are copied into the project.
The Asset Store, Unity's marketplace, distributes packages in this format.
SDK vendors also offer Unity packages on their own sites, in either format.

\paragraph{Dependencies of dependencies.}
A package that a developer adds to a project can depend on other code, which then enters the game as well.
What the developer adds is a \emph{direct} dependency of the game, and what another dependency brings in is a \emph{transitive} one.
When a developer adds a Unity package, the package manager also installs the Unity packages that the package declares as its dependencies, as in ecosystems such as npm and Maven.
A package can also depend on libraries from other ecosystems, however, and these enter the game in other ways.
A C\# library is included in the package itself.
An Android library is either included in the same way or only declared by the package and added when the game is built.
A C/C++ library is compiled into a native library that the package includes.
The dependencies of a game therefore form a tree across four ecosystems: Unity packages, C\# libraries, Android libraries, and C/C++ libraries.

\section{GameBOM}
\label{sec:method}

GameBOM takes its name from the software bill of materials (SBOM), the list of the dependencies that a piece of software contains.
Existing SBOM tools such as Syft, Trivy, and cdxgen read these dependencies from what a project declares~\cite{prado2026mind,yu2024correctness}.
A shipped game comes without these declarations, so we build GameBOM to recover the dependencies from the game's compiled code.
This section describes GameBOM step by step, in the order of \mbox{Figure~\ref{fig:overview}}.

\subsection{Dataset}
\label{sec:dataset}

We curate a large-scale dataset of Unity games that are actively maintained and listed on Google Play.
Since Google Play does not offer APKs for download, we obtain them from APKPure,\footnote{\url{https://apkpure.com}} a third-party store that mirrors the apps on Google Play.
To leave out abandoned games, we consider only games that received an update within the past year.
Among them, we identify Unity games by two files that Unity places in a game's APK (\texttt{libil2cpp.so} and \texttt{global-metadata.dat}).
This gives 102,308 games, from which we randomly sample 40,000.
This sample size gives a margin of error of at most 0.5 percentage points at a 95\% confidence level.
For each sampled game, we collect the versions released within the past three years.
The dataset was collected on November 21, 2026, and contains 196,777 versions of 40,000 games.

\subsection{Extracting the Code}
\label{sec:extract}

Given a game's APK, the first step is to extract the code it contains.
Besides the C\# code, the third-party packages of a game bring Java code for Android and native libraries written in C or C++.
An APK therefore holds three kinds of code, each in its own place.
The names of the C\# code lie in the IL2CPP metadata (\texttt{global-metadata.dat}), from which we read every assembly with its types, methods, and fields (e.g., the method \texttt{Create} of the type \texttt{Firebase.FirebaseApp} in the assembly \texttt{Firebase.App}).
The Java code lies in the APK's DEX files, from which we read each class with its methods and fields (e.g., the method \texttt{initializeApp} of the class \code{com.google.firebase.FirebaseApp}).
Finally, the native libraries (e.g., \code{libFirebaseCppApp-13_6_0.so}) are the files under \texttt{lib/arm64-v8a/}, which we take as they are.

\subsection{Building the Reference Graph}
\label{sec:reference}

To identify the extracted code, we need a reference that holds every release of the third-party code a Unity game may contain.
This code comes from four ecosystems: Unity packages, C\# libraries, Android libraries, and C/C++ libraries.
A release in one ecosystem can bring in releases of the others, so we build one graph over all four rather than one list per ecosystem.

We take the public registries of each ecosystem in full (Table~\ref{tab:sources}): Unity's registry and OpenUPM for Unity packages, NuGet for C\# libraries, Maven Central and Google's Maven repository for Android libraries, and Conan Center and vcpkg for C/C++ libraries.
The reference graph covers every release that these registries list.
It also includes releases from three sources outside these registries: the packages and libraries that SDK vendors publish on their own sites and Maven repositories, a collection of Asset Store packages, and the packages built into each version of the Unity editor.

\begin{table}[t]
  \caption{Sources of the reference graph.}
  \label{tab:sources}
  \small
  \begin{tabular}{@{}llrr@{}}
    \toprule
    Ecosystem & Source & Packages & Releases \\
    \midrule
    Unity packages & Unity's registry & 349 & 10,106 \\
     & OpenUPM & 5,079 & 73,402 \\
     & Vendors & 131 & 11,146 \\
     & Asset Store & 1,722 & 2,359 \\
     & Unity editor & 112 & 370 \\
    C\# libraries & NuGet & 598,014 & 14,176,398 \\
    Android libraries & Maven Central & 1,030,505 & 23,550,589 \\
     & Google & 2,820 & 87,624 \\
     & Vendors & 1,666 & 110,826 \\
    C/C++ libraries & Conan Center & 1,954 & 4,875 \\
     & vcpkg & 2,133 & 2,300 \\
    \bottomrule
  \end{tabular}
\end{table}

In the graph, every release is a node, and releases are linked in three ways.
Two of them can be read from a release itself, so we unpack each release and derive them from its files.
A release \emph{carries} what lies inside it: its own assemblies, Java classes, and native libraries, and sometimes a whole release from another ecosystem.
For example, the Unity package Newtonsoft Json 3.2.1 carries release 13.0.2 of the NuGet library \texttt{Newtonsoft.Json}.
We link two such releases when a file carried by one is identical to a file that the other's registry publishes.
A release \emph{asks for} what it declares as a dependency: a Unity package names other packages in its \texttt{package.json} and the Android libraries that it needs in a separate dependency file (\texttt{*Dependencies.xml}), and an Android library names other libraries in its POM.
What a release carries has the version it was released with, whereas what it asks for is resolved for each game, possibly to a newer version.

The third way cannot be read from any release: a C/C++ library that is \emph{compiled into} a native library leaves neither a file nor a declaration behind.
We find these links when the code is matched (\mbox{Section~\ref{sec:match}}).

\subsection{Matching the Code}
\label{sec:match}

The next step finds, for each assembly, class, and native library extracted from a game, the releases in the reference graph that it can come from.
We say that such a release \emph{fits}.
How we decide this depends on what happens to the code when the game is built (Table~\ref{tab:match}).

\begin{table}[t]
  \caption{What is compared for each kind of code.}
  \label{tab:match}
  \small
  \begin{tabular}{@{}l>{\raggedright\arraybackslash}p{2.5cm}>{\raggedright\arraybackslash}p{3.6cm}@{}}
    \toprule
    Code & From the game & A release fits if \\
    \midrule
    C\# code & types, methods, and fields of an assembly & its assembly of the same name has all of them \\
    Java code & classes with their methods and fields & it has every class, with the same methods and fields \\
    Native library & the binary & it carries the same binary \\
    C/C++ library & names that a native library exports & its source defines at least eight of them \\
    \bottomrule
  \end{tabular}
\end{table}

When a game is built, the C\# and Java code that it does not use may be removed~\cite{unityil2cpp,unityandroidsettings}.
The code left in a game is therefore a subset of the code in the release that it comes from.
A C\# assembly of a game is compared with the assemblies of the same name in the reference.
A release fits if every type, method, and field of the game's assembly is in the release's assembly.
The Java classes of a game that have the names of a library's classes are compared with each release of that library.
A release fits if each of these classes is in the release, with the same methods and fields as in the game.

A native library is already compiled in the release that carries it, and it is not changed when the game is built.
A release therefore fits only if it carries the same binary as the one in the game.
We recognize the same binary by the build ID in the file, or by a hash of its contents when the file has none.

The C/C++ libraries that are compiled into a native library are dependencies of the game as well.
We take a C/C++ library to be compiled into a native library of a game when this file exports at least eight of the names that the library's source defines.

Code that fits no release is not identified.
It may be the developer's own, come from a release outside the reference, or have had its names obfuscated by the build.
Code that does fit a release often fits several releases of the same dependency.
Many releases of a C\# or Java library share the names of their types, methods, and fields and differ only in the code inside the methods.
A native library may be carried unchanged by several releases.
The names that a C/C++ library defines change little from release to release.
Choosing among the fitting releases is the task of the next step.

\subsection{Identifying Versions}
\label{sec:settle}

To choose among the fitting releases of a dependency, we gather further evidence of its version.
Each piece of evidence either states the version outright or rules out some of the fitting releases.

The build of a game leaves version numbers in the APK.
Since version 2022.2, Unity's build records in the IL2CPP metadata the paths of the source files that it compiles.
For a package installed through Unity's package manager, these paths contain a folder named \code{<package>@<version>}, in which a hash that identifies one release may stand for the version (e.g., \code{com.unity.purchasing@6d21c7e374c4} for In-App Purchasing 5.1.2).
The build also records the version of the Unity editor, which determines the release of every package built into that editor.
Some Android libraries are published with a small text file that gives their version, and the build packs it into the APK (e.g., \code{play-services-base.properties}, which reads \texttt{version=18.9.0}).
Because such a folder or file is named after its dependency, it identifies the dependency even when the build has obfuscated the names of~its~code.\looseness=1

The code of a dependency may state its version as well.
Many C\# and Java libraries keep their version as a string in one of their classes, where it can still be read in the game (e.g., \texttt{22.0.1} in the class \code{com.google.firebase.BuildConfig} of \texttt{firebase-common}).
A fitting release with another string is ruled out.

The neighbors of a dependency in the reference graph are further evidence.
What a release carries comes into the game with it, so a fitting release is ruled out when the files it carries are not the ones in the game.
For example, the native library \code{libFirebaseCppApp-13_6_0.so} in a game is carried only by release 13.6.0 of Firebase App, which determines the release of this package.
Conversely, once the release of a dependency is known, so are the releases that it carries.
What a release asks for is resolved by the build, which takes the highest version that any dependency of the game asks for, so the fitting releases below that version are ruled out.
When Services Core 1.16.0 asks for Newtonsoft Json 3.2.1, no earlier release of Newtonsoft Json remains.

A C/C++ library that is compiled into a native library offers little of this evidence.
It brings no version file, the strings of a native library are not tied to any one of the libraries inside it, and the names that it exports change little from release to release.
For these libraries, we therefore go further.
Many of them export a function that returns their version, so we load the game's native library on its own, without launching the game, and call this function (e.g., \texttt{sentry\_sdk\_version} in \texttt{libsentry.so} returns \texttt{0.12.2} for \texttt{sentry-native}).
For a library without such a function, we compile the source files in which its fitting releases differ and keep the releases whose functions are, instruction for instruction, those of the game's native library.

Where several fitting releases are still left, nothing in the game tells them apart, and we conservatively take the newest that predates the game.
With the versions identified, the dependency tree of the game is recovered.

\subsection{Finding the Fix}
\label{sec:fix}

The next step finds the security fixes among the releases of each dependency.
Where a fix can be found depends on the ecosystem of the dependency.

For C\#, Android, and C/C++ libraries, fixes are recorded in public advisory databases, of which we use OSV\footnote{\url{https://osv.dev}} and NVD.\footnote{\url{https://nvd.nist.gov}}
An advisory names a library and the release that fixed a flaw in it.
For example, \mbox{GHSA-5crp-9r3c-p9vr} reports a flaw in \texttt{Newtonsoft.Json} that was fixed in release 13.0.1.
We call a fix that is recorded in an advisory \emph{listed}.

Neither database covers Unity packages, so their security fixes are not announced.
Their change logs describe a security fix as an ordinary bug fix or do not mention it at all.
We call such a fix \emph{silent}.

To find silent fixes, we compare consecutive releases of a package, restricted to the code that the build of an Android game uses.
The differences are far too many for a person to read, so we let a language model read them and name the changes that fix a security flaw, which we then check by hand.
We count a flaw as a security flaw when it lets one party read, manipulate, or disrupt another party's game or data.

\subsection{Writing a PoC}
\label{sec:poc}

For each fix, the next step writes a proof of concept (PoC), a short script that calls the dependency directly with a crafted input and reports whether the flaw is still there.
For example, the fix for \mbox{GHSA-5crp-9r3c-p9vr} limits the nesting depth of a document to 64 levels.
Its PoC hands \texttt{Newtonsoft.Json} a document nested 200 levels deep and reports the flaw if the document is read and the fix if it is rejected.

A language model writes the PoC, from the advisory for a listed fix and from the differences between the two releases for a silent one.
Because the model can be wrong, we validate every PoC by running it on the releases of the dependency.
A PoC is accepted only if it reports the flaw on the releases before the fix and no longer from the fix on.

\subsection{Testing the Game's Code}
\label{sec:harness}

The last step runs each accepted PoC on a game's own compiled copy of the dependency.
The version of this copy does not always tell whether the flaw is there, because the build may have removed the flawed code and the developer may have modified the \mbox{dependency}.

To test games at scale, we built a harness, a program that loads only the code of a game and lets the PoC call it, without launching the game.
Java classes and native libraries are loaded directly.
C\# code needs one more step, in which the harness first starts the game's own IL2CPP runtime.
When the loaded code asks the operating system for something, such as the list of installed apps, the harness answers in its place.
A PoC run on a game reports the flaw, reports the fix, or finds that the build has removed the code that~it~calls.

\section{Evaluation}
\label{sec:evaluation}

In this section, we apply GameBOM to our dataset and answer the following research questions:
\begin{itemize}
  \item \textbf{RQ1 (Dependencies):} What third-party dependencies do Unity games contain, and how do they get into a game?
  \item \textbf{RQ2 (Outdatedness):} How outdated are these dependencies?
  \item \textbf{RQ3 (Updates):} Do games update their dependencies when they release new versions, and how often?
  \item \textbf{RQ4 (Vulnerability):} To what extent are games affected by security flaws in their dependencies?
  \item \textbf{RQ5 (Fixability):} Can the developer of a game get a fix by updating its dependencies? If not, who must release an update first?
\end{itemize}
To complement these questions, we also conduct a case study that shows how such a flaw can be exploited in a game on Google Play.

We run GameBOM on a Linux server with two 64-core AMD EPYC 7713 processors and 2\,TB of memory, and on two Apple M4 machines with 16\,GB and 24\,GB of memory.
As the language model, we use GPT-6 Sol.\footnote{\url{https://developers.openai.com/api/docs/models/gpt-6-sol}}

\subsection{RQ1: Dependencies}
\label{sec:rq1}

\begin{figure}[t]
  \centering
  \includegraphics{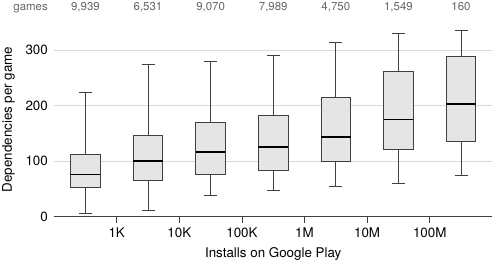}
  \caption{Dependencies per game by installs. Boxes show quartiles, whiskers the 5th and 95th percentiles.}
  \label{fig:installs}
\end{figure}

GameBOM identifies 6,320 distinct dependencies in the 40,000 games, and a game contains a median of 111 of them.
More popular games contain more dependencies (Figure~\ref{fig:installs}).
The median rises from 76 for games with fewer than 1,000 installs on Google Play to 203 for games with at least 100 million.

\begin{table}[ht]
  \caption{Dependencies of the games by ecosystem.}
  \label{tab:dependencies}
  \small
  \begin{tabular}{@{}lrrr@{}}
    \toprule
    Ecosystem & Games with any & Median per game & Direct \\
    \midrule
    Unity packages & 98.6\% & 15 & 71.9\% \\
    C\# libraries & 64.3\% & 1 & 26.2\% \\
    Android libraries & 95.4\% & 92 & 6.3\% \\
    C/C++ libraries & 61.7\% & 1 & 17.2\% \\
    \bottomrule
  \end{tabular}
\end{table}

These dependencies come from four ecosystems, with a median of 15 Unity packages, 1 C\# library, 92 Android libraries, and 1 C/C++ library per game (Table~\ref{tab:dependencies}).
Of these, a median of 16 are direct, and the others are transitive.
Unity packages are mostly direct (71.9\%), whereas the libraries of the other three ecosystems are mostly transitive.
For example, the C/C++ library FlatBuffers is in 49.4\% of the games because it is compiled into the native library of the Unity package Firebase App.

\answer{1}{A Unity game contains a median of 111 third-party dependencies from four ecosystems. Of these, a median of 16 are direct, and the others are brought by other dependencies.}

\subsection{RQ2: Outdatedness}
\label{sec:rq2}

We measure the outdatedness of a dependency in two ways.
The first is its \emph{age}, that is, the time between the day the release in the game was published and the day the game's newest version was published.
It shows how old the code is when developers ship it.
The median age is 902 days, about two and a half years (Table~\ref{tab:outdatedness}).
Unity packages are the youngest and C/C++ libraries the oldest.

\begin{table}[ht]
  \caption{Median age and lag of the dependencies in days.}
  \label{tab:outdatedness}
  \small
  \begin{tabular*}{\columnwidth}{@{\extracolsep{\fill}}lrr@{}}
    \toprule
    Ecosystem & Age & Lag \\
    \midrule
    Unity packages & 303 & 235 \\
    C\# libraries & 1,365 & 1,027 \\
    Android libraries & 991 & 811 \\
    C/C++ libraries & 1,932 & 1,732 \\
    \midrule
    All & 902 & 709 \\
    \bottomrule
  \end{tabular*}
\end{table}

\begin{figure}[b]
  \centering
  \includegraphics{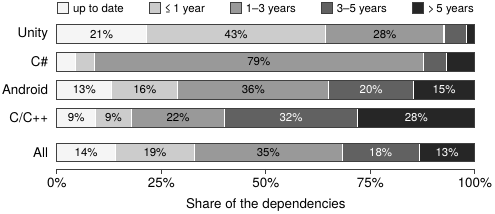}
  \caption{Lag behind the newest release by ecosystem.}
  \label{fig:lag}
\end{figure}

The second is its \emph{technical lag}~\cite{zerouali2018empirical}, that is, the time between the day the release in the game was published and the day the newest stable release of the dependency was published.
It shows how much of the dependency's development the game is missing.
The median lag is 709 days, about two years, and is again lowest for Unity packages and highest for C/C++ libraries.
Figure~\ref{fig:lag} shows how the lag is distributed.
Of all dependencies, 14.1\% are up to date, and 13.3\% are more than five years behind.

\answer{2}{When a new version of a Unity game is released, its dependencies are a median of 902 days old. They are a median of 709 days behind their newest release.}

\subsection{RQ3: Updates}
\label{sec:rq3}

To answer this question, we compare the versions of each game in our dataset.
Of the 40,000 games, 30,045 have more than one version, with a median of 5 versions.
We follow each dependency through the versions of its game and count it as updated when a later version contains a newer release of it.

Of the dependencies that a game contains in more than one version, 68.4\% are never updated (Table~\ref{tab:updates}).
This share is lowest for Unity packages and highest for C\# libraries.
Notably, among Unity packages, this share differs by where a package comes from.
Packages from Unity's registry, which the package manager updates on request, are never updated in 49.1\% of the cases in which a newer release was available.
For packages from the Asset Store, whose files are copied into the game's project, this share is 90.6\%.

\begin{table}[ht]
  \caption{Updates of the dependencies by ecosystem.}
  \label{tab:updates}
  \small
  \begin{tabular*}{\columnwidth}{@{\extracolsep{\fill}}lrr@{}}
    \toprule
    Ecosystem & Never updated & Days per update \\
    \midrule
    Unity packages & 62.5\% & 330 \\
    C\# libraries & 97.7\% & 351 \\
    Android libraries & 68.7\% & 366 \\
    C/C++ libraries & 89.7\% & 448 \\
    \midrule
    All & 68.4\% & 360 \\
    \bottomrule
  \end{tabular*}
\end{table}

For a dependency that is updated at least once, we divide the time over which we follow it by the number of its updates.
The median is one update every 360 days.
Over the same time, the games release a new version every 91 days at the median, so such a dependency is updated once in four versions of its game.
Unity packages are updated at the shortest intervals and C/C++ libraries at the longest.

\answer{3}{Of the dependencies of a game, 68.4\% are never updated across its versions. Those that are updated get one update every 360 days at the median, while their game releases a new version every 91 days.}

\subsection{RQ4: Vulnerability}
\label{sec:rq4}

To answer this question, we run the accepted PoCs on the games.
They cover 469 flaws in 79 dependencies.
Of these flaws, 299 have a listed fix and 170 a silent one.
Table~\ref{tab:examples} gives two examples from each ecosystem.

\begin{table}[t]
  \caption{Examples of flaws and the games they affect.}
  \label{tab:examples}
  \small
  \begin{tabular*}{\columnwidth}{@{\extracolsep{\fill}}l>{\raggedright\arraybackslash}p{4.5cm}r@{}}
    \toprule
    Dependency & Flaw & Games \\
    \midrule
    \multicolumn{3}{@{}l}{\emph{Unity packages}} \\
    Addressables & Copies memory out of bounds when a downloaded catalog is truncated & 4,768 \\
    Authentication & Accepts a sign-in callback from another app without checking its state & 2,520 \\
    \multicolumn{3}{@{}l}{\emph{C\# libraries}} \\
    Newtonsoft.Json & Crashes on a deeply nested document & 297 \\
    MessagePack & Lets nested arrays exceed the limit on buffer length & 282 \\
    \multicolumn{3}{@{}l}{\emph{Android libraries}} \\
    Guava & Allocates as much memory as a serialized stream states & 26,801 \\
    OkHttp & Accepts a certificate issued for another host & 689 \\
    \multicolumn{3}{@{}l}{\emph{C/C++ libraries}} \\
    SQLite & Reads out of bounds in its full-text search & 399 \\
    OpenSSL & Takes exponential time to verify a crafted certificate chain & 212 \\
    \bottomrule
  \end{tabular*}
\end{table}

We count a game as affected by a flaw when the release in the game predates the fix and the PoC reports the flaw on the game's own code.
Tools that match versions against advisories check only the first condition~\cite{ponta2020detection}.
This would count too many games, because the build removes the C\# and Java code that a game does not use.
For these two kinds of code, in 11.4\% of the cases in which the release in a game predates the fix, the flawed code is no longer in~the~game.

The PoCs confirm that 79.3\% of the 40,000 games are affected by at least one flaw (Table~\ref{tab:flaws}).
An affected game contains a median of 2 flaws.
More popular games are also affected more often.
The share rises from 69.5\% for games with fewer than 1,000 installs to 83.1\% for games with at least 100 million.

The 299 listed flaws affect 68.9\% of the games.
The most widespread one is the flaw in Guava.
Its advisory was published one month before our dataset was collected, leaving developers little time to update.
However, even without it, the listed flaws affect 47.8\% of the games.

\begin{table}[ht]
  \caption{Flaws and affected games by ecosystem.}
  \label{tab:flaws}
  \small
  \begin{tabular*}{\columnwidth}{@{\extracolsep{\fill}}lrrrr@{}}
    \toprule
     & & & \multicolumn{2}{c}{Flaws per game} \\
    \cmidrule{4-5}
    Ecosystem & Flaws & Affected games & Median & Most \\
    \midrule
    Unity packages & 170 & 13,488 (33.7\%) & 3 & 28 \\
    C\# libraries & 53 & 809 (2.0\%) & 2 & 16 \\
    Android libraries & 123 & 27,118 (67.8\%) & 2 & 59 \\
    C/C++ libraries & 123 & 1,112 (2.8\%) & 2 & 30 \\
    \midrule
    All & 469 & 31,703 (79.3\%) & 2 & 64 \\
    \bottomrule
  \end{tabular*}
\end{table}

The 170 silent flaws, all in Unity packages, affect 33.7\% of the games.
The change logs of the packages name 3 of them as security fixes and describe the others as ordinary bug fixes or do not mention them.
For 10.3\% of the games, the silent flaws are the only flaws, so a tool that matches versions against advisories finds nothing in these games.

\answer{4}{Of the games, 79.3\% are affected by at least one security flaw of their dependencies. A third of the games are affected by flaws of Unity packages that no advisory lists.}

\subsection{RQ5: Fixability}
\label{sec:rq5}

To answer this question, we update each game as far as its developer could.
We set the direct dependencies to their newest releases, moving to a newer Unity editor where a release requires one.
The transitive dependencies then follow, each in the release that the updated dependencies carry or ask for.
A flaw found in RQ4 can be fixed by updating when the updated game no longer contains a release that has it.

The 469 flaws affect the games in 99,266 cases, counting each flaw once for every game that it affects.
Updating fixes 45.9\% of these cases, and only 13.5\% of the affected games can fix all of their flaws this way.
Whether updating fixes a case depends on how the flawed dependency got into the game (Table~\ref{tab:fixability}).

A direct dependency is in the game in the release that the developer chose, so the developer can move to a release with the fix.
Updating fixes 99.4\% of the cases in which the flawed dependency is direct.
However, 94.7\% of the affected games have at least one flaw in a transitive dependency, whose release is not the developer's choice.
It is set by the dependency that brought it, which either carries it or asks for it.

\begin{table}[ht]
  \caption{Flaws that can be fixed by updating, by how the flawed dependency got into the game.}
  \label{tab:fixability}
  \small
  \begin{tabular*}{\columnwidth}{@{\extracolsep{\fill}}lrr@{}}
    \toprule
    Flawed dependency & Cases & Fixable \\
    \midrule
    Direct & 29,546 & 99.4\% \\
    Carried by another dependency & 1,809 & 9.6\% \\
    \quad C\# libraries & 492 & 3.9\% \\
    \quad C/C++ libraries & 1,317 & 11.7\% \\
    Asked for by another dependency & 67,911 & 23.6\% \\
    \quad Unity packages & 18,333 & 53.8\% \\
    \quad Android libraries & 49,578 & 12.5\% \\
    \midrule
    All & 99,266 & 45.9\% \\
    \bottomrule
  \end{tabular*}
\end{table}

\begin{figure}[b]
  \centering
  \includegraphics{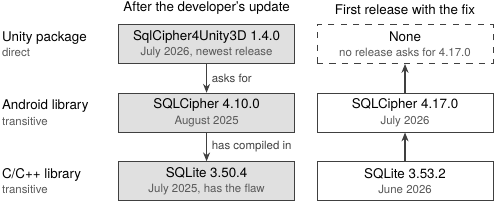}
  \caption{What a game contains after its developer updates (left) and the first releases with the fix (right).}
  \label{fig:path}
\end{figure}

A dependency that carries another one holds a copy of it inside its own release, such as a C\# library inside a Unity package or a C/C++ library compiled into a native library.
The copy changes only when this dependency itself releases a version with a newer one.
Updating fixes only 9.6\% of the cases in which the flawed dependency is carried, because a dependency that carries such a copy mostly keeps it when it releases a new version.
For example, every release of the Unity package of Backtrace since 3.9.0 of June 2024 carries OpenSSL 1.1.1o of May 2022, although OpenSSL fixed two flaws of this release in 1.1.1u in May 2023.

A dependency that asks for another one only names a version, and the build takes the highest version that any dependency of the game asks for.
The fix therefore arrives as soon as one of them asks for a release that has it.
Updating fixes 23.6\% of the cases in which the flawed dependency is asked for.
In the others, even the highest request after the update is still for a release with the flaw.

In real games, a flawed dependency often lies beneath several others, and the fix has to pass each of them.
In 62.7\% of the cases that cannot be fixed, it has to pass two or more.
Figure~\ref{fig:path} shows such a path.
SQLite fixed an out-of-bounds read in June 2026, and SQLCipher, an Android library that has SQLite compiled in, took up the fix a month later.
The newest release of the Unity package SqlCipher4Unity3D, however, still asks for an earlier release of SQLCipher, so a developer who updates this package still ships SQLite with the flaw.

\answer{5}{By updating its dependencies, a developer can fix 45.9\% of the flaws that affect a game, and only 13.5\% of the affected games can fix all of their flaws this way. The other flaws are in transitive dependencies, where the dependency that carries or asks for them must release first.}

\subsection{Case Study}
\label{sec:case}

To showcase how a flaw in a dependency can pose an immediate threat to players, we conduct a case study on a game from our dataset.
STAY LINKED \& CHAINED\footnote{\url{https://play.google.com/store/apps/details?id=com.bn.staylinked.game}} is a cooperative game on Google Play in which the players of a match climb together, chained to one another.
It uses Netcode for GameObjects, a Unity package for multiplayer games.
GameBOM identifies release 2.2.0 of this package as a direct dependency of the game, and the game is affected by one of its silent flaws (RQ4).

The flaw lies in \code{ReadValueSafe}, the method with which the package reads a string from a network message.
The message states how many characters the string has.
The method first checks that this number does not exceed what the message holds.
For a message that states $2^{30}$ characters, the computation in this check overflows and yields a negative number.
A negative number does not exceed what the message holds, so the check passes.
The method then creates a string of $2^{30}$ characters, which takes 2\,GB of memory, and the program crashes.
Unity fixed the flaw in release 2.13.1, but the change log of this release describes it as an issue that ``could result in an editor crash.''

\begin{figure}[t]
  \centering
  \includegraphics{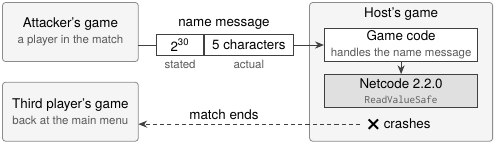}
  \caption{The attack on a match of STAY LINKED \& CHAINED. The name message states $2^{30}$ characters and holds five.}
  \label{fig:case}
\end{figure}

In a shipped game, such a message can come from another player.
Figure~\ref{fig:case} shows how this happens in STAY LINKED \& CHAINED.
One player hosts a match, and the host's game acts as the server, to which the games of the other players send their messages.
One of these messages holds a player's name.
In the host's game, the code that handles this message reads the name with \code{ReadValueSafe} and shows it above the player's character.
A single name message that states $2^{30}$ characters therefore crashes the host's game, and with the server gone, the match ends for all its players.
The attacker can be any player, since the game lists open matches to every player who is online, and anyone can join them.\looseness=-1

We tried this attack in a match with three players of our own.
The games of the host and of the third player were left untouched, and the attacker's game was modified only in memory, while it was running.
We had the attacker's game send a name of five characters.
Just before the name message left the game, we intercepted it and changed the number of characters that it stated to $2^{30}$.
We also recomputed the hash that Netcode attaches to its messages to detect corruption, since the host discards a message whose hash does not match.
Within three seconds, the host's game ran out of memory and crashed, and the match was over for the third player as well, whose game returned to its main menu.

This attack exploits a flaw whose fix is older than the game.
When the game was first published, release 2.13.1 had been out for seven weeks, yet the game shipped with release 2.2.0, which was 20 months old by then.
The package is a direct dependency of the game, so the developer can move to a release with the fix (RQ5).
The same flaw affects 174 games of our dataset, of which 23 have at least 1 million installs and 5 at least 10 million.

We chose this game because its online matches can be hosted and joined with our own players, so that the attack affected no other player.
We reported the flaw to the developer of the game.

\section{Discussion}
\label{sec:discussion}

Our evaluation shows that most Unity games contain flaws in their dependencies that newer releases have already fixed.
We discuss five measures that would bring these fixes to the games.

\paragraph{Announcing fixes.}
Unity has the means to announce the security fixes of its packages, but does not use them.
It publishes security advisories, and it can mark a release with a critical issue as deprecated, so that the editor warns every project that uses the release~\cite{unitysecurity,unitydeprecated}.
Yet no advisory mentions any of the 127 silent flaws that we found in packages from its registry (RQ4), and no release with one of these flaws has the mark.
The remaining 43 silent flaws are in packages of other publishers, such as AppLovin MAX, Photon, and YooAsset, and have no advisory either.
If Unity and the other publishers announced every security fix, developers would know which updates they need.
Unity's package manager could then warn them, as NuGet does~\cite{nugetaudit}.

\paragraph{Supporting older editors.}
Unity brings a fix of its engine to older editors, but a fix of a package often needs a newer one.
When it fixed a flaw of the engine in October 2025, Unity released fixed editors for every version back to Unity 2019.1, including versions that it no longer supports~\cite{unitycve}.
A flaw of a package is fixed only in a new release of the package, and a new release may require a newer editor.
For example, the fix for an out-of-bounds memory access in 2D Common requires Unity 6000.5, although most games with this flaw are built with Unity 6000.3, a version with long-term support.
The silent flaws in packages from Unity's registry affect 11,674 games.
Of these games, 57.3\% need a newer editor for at least one of the fixes.
Unity could release the security fix of a package for the editors that games are built with, as it does for its engine.

\paragraph{Updating what packages carry.}
Packages have dependencies of their own, and their publishers do not keep them up to date either (RQ5).
For example, 61.6\% of the games contain the package Newtonsoft Json from Unity's registry, which carries nothing but the C\# library of the same name.
The newest release of this package, of October 2025, still carries the library's release of November 2022, although two newer ones were out by then.
C\# libraries mostly reach a game in such a package, and 97.7\% of them are never updated (RQ3).
Publishers should update what a package carries with each of its releases, as game developers are expected to update the package.

\paragraph{Packaging code for updates.}
Much third-party code reaches games in a format that is not made for updates.
This format is the asset package, whose files are copied into the game's project, and Unity itself recommends it for one-time imports of art~\cite{unitypackagetypes}.
Yet asset packages from the Asset Store, such as the animation library DOTween Pro, bring third-party code into 51.1\% of the games.
Games almost never update these packages (RQ3).
In the other format, UPM, a package is updated directly in the editor by choosing a newer version~\cite{unitypackagetypes}.
Publishers who sell code on the Asset Store cannot use it, because the store does not yet accept paid packages in the UPM format~\cite{unityassetstoreupm}.
Unity could open the UPM format to all packages of the Asset Store and require it for those that contain code.

\paragraph{Setting deadlines.}
Developers do update when Google Play sets a deadline.
Google Play deprecates every version of its Billing Library after two years and then accepts no update of a game that still uses it~\cite{googlebilling}.
Unity IAP is the package that sells items through this library.
It is never updated in 26.5\% of the cases in which a newer release was available, about half the share of the other packages from Unity's registry (50.9\%).
Google Play has a deadline for flawed SDKs as well.
Once the owner of an SDK reports that a version has a critical issue, a game that uses this version has to move to a newer one within 90 days~\cite{googleplaysdks}.
To see which SDKs a game uses, Google Play reads a list in which the Android build records the name and version of each library that it takes from a repository~\cite{googleplaysdks}.
In 12.7\% of the games, however, a Unity package carries an Android library as a file, for example the GameAnalytics SDK.
The build then has only the file, without the name and version that the library has in a repository~\cite{agpdependencies}, so Google Play does not find it.
If such a package asked for the library instead of carrying it, the build would take it from a repository, and Google Play could apply the same deadline to it.

\section{Threats to Validity}
\label{sec:threats}

\paragraph{Internal validity.}
Although the reference graph holds 38 million releases (Table~\ref{tab:sources}), a game may contain code from a release that is not among them.
GameBOM does not identify such code, so a game may have more dependencies than we report.

The version that GameBOM identifies for a dependency may be wrong as well.
For 18.3\% of the dependencies in RQ2, several releases still fit.
We take the newest that predates the game, so RQ2 may understate their outdatedness.
For the other dependencies, the evidence leaves a single release, and the PoCs offer an independent check of it.
Each PoC is run both on the release itself and on the game's own code.
If the release were wrong, the two runs could disagree.
Where both give a result, they disagree in only 1.9\% of the cases.

We rely on a language model to find the silent fixes and to write the PoCs, and a model makes mistakes.
The model may take an ordinary change for a security fix, so we check by hand every fix that it reports.
A PoC that it writes may be faulty as well, and we accept a PoC only if it reports the flaw on the releases before the fix and no longer after it.
For a security fix that the model overlooks, we have no remedy, so the 170 silent flaws that we report are a lower bound.

We miss some flaws in the 13.7\% of the games whose build obfuscates the names of their Java code.
A PoC calls code by its name and cannot test such code, so we count no flaw of an Android library in these games.
Among the games whose Java code is not obfuscated, 85.2\% are affected, and the 79.3\% that we report for all games is therefore likely an underestimate.

A PoC calls the dependency directly, so an affected game is not necessarily one that can be attacked.
For example, the PoC for \texttt{Newtonsoft.Json} hands the library a deeply nested document.
An attacker can do so only if the game reads documents that come from outside.
We do not analyze how each game uses~its~\mbox{dependencies}.

Finally, a newer release may change the API that the game's code calls~\cite{derr2017keep}, or break the game when it runs~\cite{huang2019uptocrash}.
In RQ5, we do not build the updated games and assume that every update succeeds.
The 45.9\% of flaws that updating alone can fix is therefore an upper bound, and the developer may still have to adapt the game to the updated dependencies.

\paragraph{External validity.}
Our study focuses on Android due to its inherent openness.
We leave the games of other platforms to future work.
Our dataset also excludes the games that received no update within the past year.
Such games are likely abandoned, and studying them would be of little value.

\section{Related Work}
\label{sec:related}

\paragraph{Outdated dependencies.}
In package ecosystems such as npm and Maven, every project declares what it depends on.
Many studies have used these declarations to examine whether projects keep their dependencies up to date.
Kula et al.\ studied more than 4,600 Java projects on GitHub and found that many keep outdated dependencies~\cite{kula2018developers}, and Stringer et al.\ found the same across 14 package ecosystems~\cite{stringer2020technical}.
Other studies examine how security flaws travel down the dependency chain.
In npm, a flaw in a package spreads to the packages that depend on it~\cite{decan2018impact}, and its fix reaches them only with a delay~\cite{chinthanet2021lags}.
Pashchenko et al.\ found that the developers of Java libraries can fix 82\% of their vulnerable dependencies themselves by updating a direct dependency~\cite{pashchenko2018vulnerable}.
In Maven, Zhang et al.\ found that 58.7\% of the flaws still affected more than half of the libraries down the chain~\cite{zhang2023mitigating}.
All of these findings rest on the dependencies that projects declare.
A package can contain more than it declares, however.
Dietrich et al.\ found 727 vulnerable copies of Java libraries inside other Maven packages, where no declaration reveals them~\cite{dietrich2024security}.
Xu et al.\ found that PyPI and Maven projects also use vulnerable C libraries, a dependency across ecosystems that their build tools do not report~\cite{xu2022insight}.

A second line of work looks at the software that users actually run, such as websites and mobile apps.
Here, researchers have only the shipped product and must identify the libraries inside it.
Lauinger et al.\ examined more than 133,000 websites, 37\% of which include a JavaScript library with a known flaw~\cite{lauinger2017thou}.
Duan et al.\ analyzed 1.6 million Android apps and found C/C++ or Java libraries with a known flaw in more than 100,000 of them~\cite{duan2017identifying}.
For Java libraries, Backes et al.\ found that app developers adopt new versions slowly~\cite{backes2016reliable}.
Yet Derr et al.\ estimated that 85.6\% of these libraries could be upgraded by at least one version without changes to the app's code~\cite{derr2017keep}.
Huang et al.\ later tested such upgrades on 3,000 apps and found this estimate too high, since an upgrade can still fail when the app runs~\cite{huang2019uptocrash}.
For native libraries, Almanee et al.\ reported that app developers take 529 days on average to apply a security patch~\cite{almanee2021too}.
Almost half of the APKs that Zhang et al.\ analyzed contain outdated native libraries~\cite{zhang2026iceberg}.
Wen et al.\ showed that the JavaScript engines embedded in apps remain outdated for extended periods~\cite{wen2024keep}.
Most of these studies examine only one kind of library.
We examine the third-party code of Unity games as a whole and follow their dependencies across four ecosystems (Unity packages, C\# libraries, Android libraries, and C/C++ libraries).

\paragraph{Identifying third-party code.}
Studies of shipped apps rely on tools that identify the libraries in an app.
For Java code, LibScout~\cite{backes2016reliable}, LibID~\cite{zhang2019libid}, ATVHunter~\cite{zhan2021atvhunter}, and LibScan~\cite{wu2023libscan} compare the bytecode of an app with known versions of libraries.
For native code, LibRARIAN compares a native library with known binaries to determine its version~\cite{almanee2021too}.
OSSPolice handles both kinds of code~\cite{duan2017identifying}.
None of these tools covers the C\# code of a Unity game.
\mbox{GameBOM} covers Java code, native code, and C\# code compiled by IL2CPP, and it also shows which dependency brought in which.

\paragraph{Finding silent fixes.}
Not every security fix is announced.
In seven package ecosystems, Imtiaz et al.\ examined the releases that fix a security flaw and found that only 39.6\% of them say so explicitly in their release notes~\cite{imtiaz2023open}.
Several approaches look for such silent fixes.
VulFixMiner is a model trained on known fixes to recognize them in the code changes of commits~\cite{zhou2021finding}.
Detectors trained in this way are not yet reliable, however, when they see the code change alone~\cite{loose2026comprehensive}.
Dunlap et al.\ compared the alerts of static analysis tools before and after a change and found 237 silent fixes in npm, Go, PyPI, and Maven projects~\cite{dunlap2023finding}.
LLM4VFD lets a language model decide whether a commit fixes a security flaw, from the commit together with its issue reports, pull requests, and similar earlier fixes~\cite{yang2025code}.
We also rely on a language model, which reads the differences between consecutive releases of a Unity package and names the changes that fix a security flaw.
Unlike these approaches, we count such a change as a security fix only if a PoC reports the flaw on the releases before it and no longer on those after it.\looseness=-1

\paragraph{Confirming flaws in shipped apps.}
Whether an app or a website contains a known flaw is commonly decided from the version of the library that it includes~\cite{almanee2021too,backes2016reliable,lauinger2017thou,zhan2021atvhunter}.
A version does not show, however, whether the flawed code is still there, since a build may remove the code that an app does not use~\cite{xie2023phunter}.
Patch presence tests examine the code instead and check whether a binary contains the fix for a known flaw.
They have been applied to Android kernel images~\cite{zhang2018fiber}, system images~\cite{dai2020bscout}, and apps~\cite{xie2023phunter}.
Yet the most direct test is to run a PoC, which triggers the flaw itself.
Wen et al.\ did so for the JavaScript engines that apps embed.
They loaded each engine into a test program, ran public PoCs on it, and found at least one working PoC for almost 70\% of these apps~\cite{wen2024keep}.
Our harness extends this approach to the C\#, Java, and native code of games.
PoCGen uses a language model to write PoCs from the reports of flaws in npm packages~\cite{simsek2026pocgen}.
We write our PoCs with a language model as well.
A silent fix has no such report, so its PoC is written from the differences between the releases in which the fix was found.\looseness=-1

\paragraph{Security and privacy of games.}
Games themselves have been the subject of security research.
Zuo and Lin used the metadata that IL2CPP keeps to analyze the native binaries of 39,121 Unity games, and found 8,233 that do not verify their payment transactions~\cite{zuo2022playing}.
Guo et al.\ examined 900 popular VR apps, which are typically built with game engines such as Unity, and searched their decompiled code for insecure code patterns and privacy leaks~\cite{guo2025meta}.
For instance, 37.2\% of these apps use an insecure random number generator.
\mbox{AutoVR} automatically triggers the user-interface events of Unity-based VR apps and thereby brings out the sensitive data that the apps expose while they run~\cite{kim2025autovr}.
None of these works studies the dependencies of games systematically.
Our study is the first to recover the dependency tree of a game, to measure how outdated its dependencies are, and to test which of their flaws remain.

\section{Conclusion}
\label{sec:conclusion}

This paper presents a large-scale study of the third-party dependencies of Unity games.
We build GameBOM, which recovers the dependency tree of a shipped game and tests the game's own code for the security flaws of its dependencies.
We apply it to 40,000 games on Google Play.
These games ship outdated dependencies and rarely update them.
When a game is released, its dependencies are typically about two years behind their newest releases.
Of the games, 79.3\% are affected by at least one security flaw that a newer release has already fixed.
A third of the games are affected by flaws of Unity packages whose fixes no advisory lists.
In a case study, one of them lets a player crash another player's game with a single message.

By updating, developers can fix fewer than half of these flaws.
They can update only the dependencies that they added themselves.
A game contains a median of 111 dependencies, of which its developer adds only 16.
The releases of the others are set by the dependencies that bring them in.
Keeping a game updated is therefore not a task for its developer alone.
Unity and the other publishers of packages have to announce their security fixes and keep the dependencies of their packages up to date.

\bibliographystyle{ACM-Reference-Format}
\bibliography{refs}


\begin{thebibliography}{49}


\ifx \showCODEN    \undefined \def \showCODEN     #1{\unskip}     \fi
\ifx \showDOI      \undefined \def \showDOI       #1{#1}\fi
\ifx \showISBNx    \undefined \def \showISBNx     #1{\unskip}     \fi
\ifx \showISBNxiii \undefined \def \showISBNxiii  #1{\unskip}     \fi
\ifx \showISSN     \undefined \def \showISSN      #1{\unskip}     \fi
\ifx \showLCCN     \undefined \def \showLCCN      #1{\unskip}     \fi
\ifx \shownote     \undefined \def \shownote      #1{#1}          \fi
\ifx \showarticletitle \undefined \def \showarticletitle #1{#1}   \fi
\ifx \showURL      \undefined \def \showURL       {\relax}        \fi
\providecommand\bibfield[2]{#2}
\providecommand\bibinfo[2]{#2}
\providecommand\natexlab[1]{#1}
\providecommand\showeprint[2][]{arXiv:#2}

\bibitem[Almanee et~al\mbox{.}(2021)]%
        {almanee2021too}
\bibfield{author}{\bibinfo{person}{Sumaya Almanee}, \bibinfo{person}{Arda
  {\"U}nal}, \bibinfo{person}{Mathias Payer}, {and} \bibinfo{person}{Joshua
  Garcia}.} \bibinfo{year}{2021}\natexlab{}.
\newblock \showarticletitle{Too Quiet in the Library: An Empirical Study of
  Security Updates in {Android} Apps' Native Code}. In
  \bibinfo{booktitle}{\emph{Proceedings of the 43rd IEEE/ACM International
  Conference on Software Engineering (ICSE '21)}}. \bibinfo{publisher}{IEEE},
  \bibinfo{pages}{1347--1359}.
\newblock
\urldef\tempurl%
\url{https://doi.org/10.1109/ICSE43902.2021.00122}
\showDOI{\tempurl}


\bibitem[{Android Developers}(2026a)]%
        {googlebilling}
\bibfield{author}{\bibinfo{person}{{Android Developers}}.}
  \bibinfo{year}{2026}\natexlab{a}.
\newblock \bibinfo{title}{Google Play Billing Library Version Deprecation}.
\newblock
\newblock
\urldef\tempurl%
\url{https://developer.android.com/google/play/billing/deprecation-faq}
\showURL{%
Retrieved December 7, 2026 from \tempurl}


\bibitem[{Android Developers}(2026b)]%
        {google64bit}
\bibfield{author}{\bibinfo{person}{{Android Developers}}.}
  \bibinfo{year}{2026}\natexlab{b}.
\newblock \bibinfo{title}{Support 64-bit architectures}.
\newblock
\newblock
\urldef\tempurl%
\url{https://developer.android.com/google/play/requirements/64-bit}
\showURL{%
Retrieved November 28, 2026 from \tempurl}


\bibitem[{Android Open Source Project}(2026)]%
        {agpdependencies}
\bibfield{author}{\bibinfo{person}{{Android Open Source Project}}.}
  \bibinfo{year}{2026}\natexlab{}.
\newblock \bibinfo{title}{Android Gradle Plugin:
  \mbox{PerModuleReport}\allowbreak\mbox{DependenciesTask}}.
\newblock
\newblock
\urldef\tempurl%
\url{https://android.googlesource.com/platform/tools/base/+/refs/heads/mirror-goog-studio-main/build-system/gradle-core/src/main/java/com/android/build/gradle/internal/tasks/PerModuleReportDependenciesTask.kt}
\showURL{%
Retrieved December 7, 2026 from \tempurl}


\bibitem[Backes et~al\mbox{.}(2016)]%
        {backes2016reliable}
\bibfield{author}{\bibinfo{person}{Michael Backes}, \bibinfo{person}{Sven
  Bugiel}, {and} \bibinfo{person}{Erik Derr}.} \bibinfo{year}{2016}\natexlab{}.
\newblock \showarticletitle{Reliable Third-Party Library Detection in {Android}
  and its Security Applications}. In \bibinfo{booktitle}{\emph{Proceedings of
  the 2016 ACM SIGSAC Conference on Computer and Communications Security (CCS
  '16)}}. \bibinfo{publisher}{ACM}, \bibinfo{pages}{356--367}.
\newblock
\urldef\tempurl%
\url{https://doi.org/10.1145/2976749.2978333}
\showDOI{\tempurl}


\bibitem[Chinthanet et~al\mbox{.}(2021)]%
        {chinthanet2021lags}
\bibfield{author}{\bibinfo{person}{Bodin Chinthanet},
  \bibinfo{person}{Raula~Gaikovina Kula}, \bibinfo{person}{Shane McIntosh},
  \bibinfo{person}{Takashi Ishio}, \bibinfo{person}{Akinori Ihara}, {and}
  \bibinfo{person}{Kenichi Matsumoto}.} \bibinfo{year}{2021}\natexlab{}.
\newblock \showarticletitle{Lags in the Release, Adoption, and Propagation of
  npm Vulnerability Fixes}.
\newblock \bibinfo{journal}{\emph{Empirical Software Engineering}}
  \bibinfo{volume}{26}, \bibinfo{number}{3} (\bibinfo{year}{2021}),
  \bibinfo{pages}{47}.
\newblock
\urldef\tempurl%
\url{https://doi.org/10.1007/s10664-021-09951-x}
\showDOI{\tempurl}


\bibitem[Dai et~al\mbox{.}(2020)]%
        {dai2020bscout}
\bibfield{author}{\bibinfo{person}{Jiarun Dai}, \bibinfo{person}{Yuan Zhang},
  \bibinfo{person}{Zheyue Jiang}, \bibinfo{person}{Yingtian Zhou},
  \bibinfo{person}{Junyan Chen}, \bibinfo{person}{Xinyu Xing},
  \bibinfo{person}{Xiaohan Zhang}, \bibinfo{person}{Xin Tan},
  \bibinfo{person}{Min Yang}, {and} \bibinfo{person}{Zhemin Yang}.}
  \bibinfo{year}{2020}\natexlab{}.
\newblock \showarticletitle{{BScout}: Direct Whole Patch Presence Test for
  {Java} Executables}. In \bibinfo{booktitle}{\emph{Proceedings of the 29th
  USENIX Security Symposium (USENIX Security '20)}}. \bibinfo{publisher}{USENIX
  Association}, \bibinfo{pages}{1147--1164}.
\newblock


\bibitem[Decan et~al\mbox{.}(2018)]%
        {decan2018impact}
\bibfield{author}{\bibinfo{person}{Alexandre Decan}, \bibinfo{person}{Tom
  Mens}, {and} \bibinfo{person}{Eleni Constantinou}.}
  \bibinfo{year}{2018}\natexlab{}.
\newblock \showarticletitle{On the Impact of Security Vulnerabilities in the
  npm Package Dependency Network}. In \bibinfo{booktitle}{\emph{Proceedings of
  the 15th International Conference on Mining Software Repositories (MSR
  '18)}}. \bibinfo{publisher}{ACM}, \bibinfo{pages}{181--191}.
\newblock
\urldef\tempurl%
\url{https://doi.org/10.1145/3196398.3196401}
\showDOI{\tempurl}


\bibitem[Derr et~al\mbox{.}(2017)]%
        {derr2017keep}
\bibfield{author}{\bibinfo{person}{Erik Derr}, \bibinfo{person}{Sven Bugiel},
  \bibinfo{person}{Sascha Fahl}, \bibinfo{person}{Yasemin Acar}, {and}
  \bibinfo{person}{Michael Backes}.} \bibinfo{year}{2017}\natexlab{}.
\newblock \showarticletitle{Keep me Updated: An Empirical Study of Third-Party
  Library Updatability on {Android}}. In \bibinfo{booktitle}{\emph{Proceedings
  of the 2017 ACM SIGSAC Conference on Computer and Communications Security
  (CCS '17)}}. \bibinfo{publisher}{ACM}, \bibinfo{pages}{2187--2200}.
\newblock
\urldef\tempurl%
\url{https://doi.org/10.1145/3133956.3134059}
\showDOI{\tempurl}


\bibitem[Dietrich et~al\mbox{.}(2024)]%
        {dietrich2024security}
\bibfield{author}{\bibinfo{person}{Jens Dietrich}, \bibinfo{person}{Shawn
  Rasheed}, \bibinfo{person}{Alexander Jordan}, {and} \bibinfo{person}{Tim
  White}.} \bibinfo{year}{2024}\natexlab{}.
\newblock \showarticletitle{On the Security Blind Spots of Software Composition
  Analysis}. In \bibinfo{booktitle}{\emph{Proceedings of the 2024 Workshop on
  Software Supply Chain Offensive Research and Ecosystem Defenses (SCORED
  '24)}}. \bibinfo{publisher}{ACM}, \bibinfo{pages}{77--87}.
\newblock
\urldef\tempurl%
\url{https://doi.org/10.1145/3689944.3696165}
\showDOI{\tempurl}


\bibitem[Duan et~al\mbox{.}(2017)]%
        {duan2017identifying}
\bibfield{author}{\bibinfo{person}{Ruian Duan}, \bibinfo{person}{Ashish
  Bijlani}, \bibinfo{person}{Meng Xu}, \bibinfo{person}{Taesoo Kim}, {and}
  \bibinfo{person}{Wenke Lee}.} \bibinfo{year}{2017}\natexlab{}.
\newblock \showarticletitle{Identifying Open-Source License Violation and 1-day
  Security Risk at Large Scale}. In \bibinfo{booktitle}{\emph{Proceedings of
  the 2017 ACM SIGSAC Conference on Computer and Communications Security (CCS
  '17)}}. \bibinfo{publisher}{ACM}, \bibinfo{pages}{2169--2185}.
\newblock
\urldef\tempurl%
\url{https://doi.org/10.1145/3133956.3134048}
\showDOI{\tempurl}


\bibitem[Dunlap et~al\mbox{.}(2023)]%
        {dunlap2023finding}
\bibfield{author}{\bibinfo{person}{Trevor Dunlap}, \bibinfo{person}{Seaver
  Thorn}, \bibinfo{person}{William Enck}, {and} \bibinfo{person}{Bradley
  Reaves}.} \bibinfo{year}{2023}\natexlab{}.
\newblock \showarticletitle{Finding Fixed Vulnerabilities with Off-the-Shelf
  Static Analysis}. In \bibinfo{booktitle}{\emph{Proceedings of the 8th IEEE
  European Symposium on Security and Privacy (EuroS\&P '23)}}.
  \bibinfo{publisher}{IEEE}, \bibinfo{pages}{489--505}.
\newblock
\urldef\tempurl%
\url{https://doi.org/10.1109/EuroSP57164.2023.00036}
\showDOI{\tempurl}


\bibitem[{Google}(2026)]%
        {googleplaysdks}
\bibfield{author}{\bibinfo{person}{{Google}}.} \bibinfo{year}{2026}\natexlab{}.
\newblock \bibinfo{title}{Using Third-Party {SDKs} in Your App}.
\newblock
\newblock
\urldef\tempurl%
\url{https://support.google.com/googleplay/android-developer/answer/10358880}
\showURL{%
Retrieved December 7, 2026 from \tempurl}


\bibitem[Guo et~al\mbox{.}(2025)]%
        {guo2025meta}
\bibfield{author}{\bibinfo{person}{Hanyang Guo}, \bibinfo{person}{Hong-Ning
  Dai}, \bibinfo{person}{Xiapu Luo}, \bibinfo{person}{Gengyang Xu},
  \bibinfo{person}{Fengliang He}, {and} \bibinfo{person}{Zibin Zheng}.}
  \bibinfo{year}{2025}\natexlab{}.
\newblock \showarticletitle{An Empirical Study on {Meta} Virtual Reality
  Applications: Security and Privacy Perspectives}.
\newblock \bibinfo{journal}{\emph{IEEE Transactions on Software Engineering}}
  \bibinfo{volume}{51}, \bibinfo{number}{5} (\bibinfo{year}{2025}),
  \bibinfo{pages}{1437--1454}.
\newblock
\urldef\tempurl%
\url{https://doi.org/10.1109/TSE.2025.3553283}
\showDOI{\tempurl}


\bibitem[Huang et~al\mbox{.}(2019)]%
        {huang2019uptocrash}
\bibfield{author}{\bibinfo{person}{Jie Huang}, \bibinfo{person}{Nataniel
  Borges}, \bibinfo{person}{Sven Bugiel}, {and} \bibinfo{person}{Michael
  Backes}.} \bibinfo{year}{2019}\natexlab{}.
\newblock \showarticletitle{{Up-To-Crash}: Evaluating Third-Party Library
  Updatability on {Android}}. In \bibinfo{booktitle}{\emph{Proceedings of the
  2019 IEEE European Symposium on Security and Privacy (EuroS\&P '19)}}.
  \bibinfo{publisher}{IEEE}, \bibinfo{pages}{15--30}.
\newblock
\urldef\tempurl%
\url{https://doi.org/10.1109/EuroSP.2019.00012}
\showDOI{\tempurl}


\bibitem[Imtiaz et~al\mbox{.}(2023)]%
        {imtiaz2023open}
\bibfield{author}{\bibinfo{person}{Nasif Imtiaz}, \bibinfo{person}{Aniqa
  Khanom}, {and} \bibinfo{person}{Laurie Williams}.}
  \bibinfo{year}{2023}\natexlab{}.
\newblock \showarticletitle{Open or Sneaky? Fast or Slow? Light or Heavy?:
  Investigating Security Releases of Open Source Packages}.
\newblock \bibinfo{journal}{\emph{IEEE Transactions on Software Engineering}}
  \bibinfo{volume}{49}, \bibinfo{number}{4} (\bibinfo{year}{2023}),
  \bibinfo{pages}{1540--1560}.
\newblock
\urldef\tempurl%
\url{https://doi.org/10.1109/TSE.2022.3181010}
\showDOI{\tempurl}


\bibitem[Kim et~al\mbox{.}(2025)]%
        {kim2025autovr}
\bibfield{author}{\bibinfo{person}{John~Y. Kim}, \bibinfo{person}{Chaoshun
  Zuo}, \bibinfo{person}{Yanjie Zhao}, {and} \bibinfo{person}{Zhiqiang Lin}.}
  \bibinfo{year}{2025}\natexlab{}.
\newblock \showarticletitle{{AutoVR}: Automated {UI} Exploration for Detecting
  Sensitive Data Flow Exposures in Virtual Reality Apps}. In
  \bibinfo{booktitle}{\emph{Proceedings of the 34th USENIX Security Symposium
  (USENIX Security '25)}}. \bibinfo{publisher}{USENIX Association},
  \bibinfo{pages}{7937--7955}.
\newblock


\bibitem[Kula et~al\mbox{.}(2018)]%
        {kula2018developers}
\bibfield{author}{\bibinfo{person}{Raula~Gaikovina Kula},
  \bibinfo{person}{Daniel~M. German}, \bibinfo{person}{Ali Ouni},
  \bibinfo{person}{Takashi Ishio}, {and} \bibinfo{person}{Katsuro Inoue}.}
  \bibinfo{year}{2018}\natexlab{}.
\newblock \showarticletitle{Do Developers Update Their Library Dependencies? An
  Empirical Study on the Impact of Security Advisories on Library Migration}.
\newblock \bibinfo{journal}{\emph{Empirical Software Engineering}}
  \bibinfo{volume}{23}, \bibinfo{number}{1} (\bibinfo{year}{2018}),
  \bibinfo{pages}{384--417}.
\newblock
\urldef\tempurl%
\url{https://doi.org/10.1007/s10664-017-9521-5}
\showDOI{\tempurl}


\bibitem[Lauinger et~al\mbox{.}(2017)]%
        {lauinger2017thou}
\bibfield{author}{\bibinfo{person}{Tobias Lauinger}, \bibinfo{person}{Abdelberi
  Chaabane}, \bibinfo{person}{Sajjad Arshad}, \bibinfo{person}{William
  Robertson}, \bibinfo{person}{Christo Wilson}, {and} \bibinfo{person}{Engin
  Kirda}.} \bibinfo{year}{2017}\natexlab{}.
\newblock \showarticletitle{Thou Shalt Not Depend on Me: Analysing the Use of
  Outdated {JavaScript} Libraries on the Web}. In
  \bibinfo{booktitle}{\emph{Proceedings of the 24th Network and Distributed
  System Security Symposium (NDSS '17)}}. \bibinfo{publisher}{Internet
  Society}.
\newblock
\urldef\tempurl%
\url{https://doi.org/10.14722/ndss.2017.23414}
\showDOI{\tempurl}


\bibitem[Loose et~al\mbox{.}(2026)]%
        {loose2026comprehensive}
\bibfield{author}{\bibinfo{person}{Nils Loose}, \bibinfo{person}{Joseph
  Bienh{\"u}ls}, \bibinfo{person}{Kristoffer Hempel}, \bibinfo{person}{Felix
  M{\"a}chtle}, {and} \bibinfo{person}{Thomas Eisenbarth}.}
  \bibinfo{year}{2026}\natexlab{}.
\newblock \showarticletitle{A Comprehensive Evaluation of Code Language Models
  for Security Patch Detection}. In \bibinfo{booktitle}{\emph{Proceedings of
  the 41st IEEE/ACM International Conference on Automated Software Engineering
  (ASE '26)}}. \bibinfo{publisher}{ACM}, \bibinfo{pages}{3075--3087}.
\newblock
\urldef\tempurl%
\url{https://doi.org/10.1145/3832783.3837538}
\showDOI{\tempurl}


\bibitem[{Microsoft}(2026)]%
        {nugetaudit}
\bibfield{author}{\bibinfo{person}{{Microsoft}}.}
  \bibinfo{year}{2026}\natexlab{}.
\newblock \bibinfo{title}{Auditing Package Dependencies for Security
  Vulnerabilities}.
\newblock
\newblock
\urldef\tempurl%
\url{https://learn.microsoft.com/en-us/nuget/concepts/auditing-packages}
\showURL{%
Retrieved December 7, 2026 from \tempurl}


\bibitem[Pashchenko et~al\mbox{.}(2018)]%
        {pashchenko2018vulnerable}
\bibfield{author}{\bibinfo{person}{Ivan Pashchenko}, \bibinfo{person}{Henrik
  Plate}, \bibinfo{person}{Serena~Elisa Ponta}, \bibinfo{person}{Antonino
  Sabetta}, {and} \bibinfo{person}{Fabio Massacci}.}
  \bibinfo{year}{2018}\natexlab{}.
\newblock \showarticletitle{Vulnerable Open Source Dependencies: Counting Those
  That Matter}. In \bibinfo{booktitle}{\emph{Proceedings of the 12th ACM/IEEE
  International Symposium on Empirical Software Engineering and Measurement
  (ESEM '18)}}. \bibinfo{publisher}{ACM}, \bibinfo{pages}{1--10}.
\newblock
\urldef\tempurl%
\url{https://doi.org/10.1145/3239235.3268920}
\showDOI{\tempurl}


\bibitem[Ponta et~al\mbox{.}(2020)]%
        {ponta2020detection}
\bibfield{author}{\bibinfo{person}{Serena~Elisa Ponta}, \bibinfo{person}{Henrik
  Plate}, {and} \bibinfo{person}{Antonino Sabetta}.}
  \bibinfo{year}{2020}\natexlab{}.
\newblock \showarticletitle{Detection, Assessment and Mitigation of
  Vulnerabilities in Open Source Dependencies}.
\newblock \bibinfo{journal}{\emph{Empirical Software Engineering}}
  \bibinfo{volume}{25}, \bibinfo{number}{5} (\bibinfo{year}{2020}),
  \bibinfo{pages}{3175--3215}.
\newblock
\urldef\tempurl%
\url{https://doi.org/10.1007/s10664-020-09830-x}
\showDOI{\tempurl}


\bibitem[Prado et~al\mbox{.}(2026)]%
        {prado2026mind}
\bibfield{author}{\bibinfo{person}{Alan Prado}, \bibinfo{person}{Olivier
  Zendra}, \bibinfo{person}{Philippe Boinot}, {and} \bibinfo{person}{Olivier
  Barais}.} \bibinfo{year}{2026}\natexlab{}.
\newblock \showarticletitle{Mind the Gap: How {SBOM} Specification Ambiguities
  Lead to Divergent Software Bills of Materials. An Empirical Tool Study}. In
  \bibinfo{booktitle}{\emph{Proceedings of the 2026 Conference on Software
  Supply Chain Offensive Research and Ecosystem Defenses (SCORED '26)}}.
\newblock
\newblock
\shownote{arXiv:2609.19920}.


\bibitem[Salza et~al\mbox{.}(2018)]%
        {salza2018developers}
\bibfield{author}{\bibinfo{person}{Pasquale Salza}, \bibinfo{person}{Fabio
  Palomba}, \bibinfo{person}{Dario Di~Nucci}, \bibinfo{person}{Cosmo D'Uva},
  \bibinfo{person}{Andrea De~Lucia}, {and} \bibinfo{person}{Filomena
  Ferrucci}.} \bibinfo{year}{2018}\natexlab{}.
\newblock \showarticletitle{Do Developers Update Third-Party Libraries in
  Mobile Apps?}. In \bibinfo{booktitle}{\emph{Proceedings of the 26th
  Conference on Program Comprehension (ICPC '18)}}. \bibinfo{publisher}{ACM},
  \bibinfo{pages}{255--265}.
\newblock
\urldef\tempurl%
\url{https://doi.org/10.1145/3196321.3196341}
\showDOI{\tempurl}


\bibitem[Simsek et~al\mbox{.}(2026)]%
        {simsek2026pocgen}
\bibfield{author}{\bibinfo{person}{Deniz Simsek}, \bibinfo{person}{Aryaz
  Eghbali}, {and} \bibinfo{person}{Michael Pradel}.}
  \bibinfo{year}{2026}\natexlab{}.
\newblock \showarticletitle{{PoCGen}: Generating Proof-of-Concept Exploits for
  Vulnerabilities in Npm Packages}.
\newblock \bibinfo{journal}{\emph{Proceedings of the ACM on Software
  Engineering}} \bibinfo{volume}{3}, \bibinfo{number}{FSE}
  (\bibinfo{year}{2026}), \bibinfo{pages}{3887--3908}.
\newblock
\urldef\tempurl%
\url{https://doi.org/10.1145/3808178}
\showDOI{\tempurl}


\bibitem[Stringer et~al\mbox{.}(2020)]%
        {stringer2020technical}
\bibfield{author}{\bibinfo{person}{Jacob Stringer}, \bibinfo{person}{Amjed
  Tahir}, \bibinfo{person}{Kelly Blincoe}, {and} \bibinfo{person}{Jens
  Dietrich}.} \bibinfo{year}{2020}\natexlab{}.
\newblock \showarticletitle{Technical Lag of Dependencies in Major Package
  Managers}. In \bibinfo{booktitle}{\emph{Proceedings of the 27th Asia-Pacific
  Software Engineering Conference (APSEC '20)}}. \bibinfo{publisher}{IEEE},
  \bibinfo{pages}{228--237}.
\newblock
\urldef\tempurl%
\url{https://doi.org/10.1109/APSEC51365.2020.00031}
\showDOI{\tempurl}


\bibitem[{Unity Technologies}(2025)]%
        {unitycve}
\bibfield{author}{\bibinfo{person}{{Unity Technologies}}.}
  \bibinfo{year}{2025}\natexlab{}.
\newblock \bibinfo{title}{Security Update Advisory: {CVE-2025-59489}}.
\newblock
\newblock
\urldef\tempurl%
\url{https://unity.com/security/sept-2025-01}
\showURL{%
Retrieved December 7, 2026 from \tempurl}


\bibitem[{Unity Technologies}(2026a)]%
        {unityandroidsettings}
\bibfield{author}{\bibinfo{person}{{Unity Technologies}}.}
  \bibinfo{year}{2026}\natexlab{a}.
\newblock \bibinfo{title}{Unity Manual: Android Player settings}.
\newblock
\newblock
\urldef\tempurl%
\url{https://docs.unity3d.com/Manual/class-PlayerSettingsAndroid.html}
\showURL{%
Retrieved December 12, 2026 from \tempurl}


\bibitem[{Unity Technologies}(2026b)]%
        {unitydeprecated}
\bibfield{author}{\bibinfo{person}{{Unity Technologies}}.}
  \bibinfo{year}{2026}\natexlab{b}.
\newblock \bibinfo{title}{Unity Manual: Deprecated Packages}.
\newblock
\newblock
\urldef\tempurl%
\url{https://docs.unity3d.com/6000.3/Documentation/Manual/pack-deprecated.html}
\showURL{%
Retrieved December 7, 2026 from \tempurl}


\bibitem[{Unity Technologies}(2026c)]%
        {unitypackagetypes}
\bibfield{author}{\bibinfo{person}{{Unity Technologies}}.}
  \bibinfo{year}{2026}\natexlab{c}.
\newblock \bibinfo{title}{Unity Manual: Differences Between Package Types}.
\newblock
\newblock
\urldef\tempurl%
\url{https://docs.unity3d.com/6000.3/Documentation/Manual/upm-package-types.html}
\showURL{%
Retrieved December 7, 2026 from \tempurl}


\bibitem[{Unity Technologies}(2026d)]%
        {unityil2cpp}
\bibfield{author}{\bibinfo{person}{{Unity Technologies}}.}
  \bibinfo{year}{2026}\natexlab{d}.
\newblock \bibinfo{title}{Unity Manual: Introduction to {IL2CPP}}.
\newblock
\newblock
\urldef\tempurl%
\url{https://docs.unity3d.com/Manual/il2cpp-introduction.html}
\showURL{%
Retrieved November 29, 2026 from \tempurl}


\bibitem[{Unity Technologies}(2026e)]%
        {unitybackends}
\bibfield{author}{\bibinfo{person}{{Unity Technologies}}.}
  \bibinfo{year}{2026}\natexlab{e}.
\newblock \bibinfo{title}{Unity Manual: Introduction to Scripting Back Ends}.
\newblock
\newblock
\urldef\tempurl%
\url{https://docs.unity.com/en-us/engine/6000.3/manual/programming-environment/scripting-backends/intro}
\showURL{%
Retrieved December 7, 2026 from \tempurl}


\bibitem[{Unity Technologies}(2026f)]%
        {unityassetstoreupm}
\bibfield{author}{\bibinfo{person}{{Unity Technologies}}.}
  \bibinfo{year}{2026}\natexlab{f}.
\newblock \bibinfo{title}{Unity Manual: Publish a UPM Package on the Asset
  Store}.
\newblock
\newblock
\urldef\tempurl%
\url{https://docs.unity.com/en-us/engine/6000.3/manual/assets-and-media/asset-store/publishing/upm}
\showURL{%
Retrieved December 7, 2026 from \tempurl}


\bibitem[{Unity Technologies}(2026g)]%
        {unitysecurity}
\bibfield{author}{\bibinfo{person}{{Unity Technologies}}.}
  \bibinfo{year}{2026}\natexlab{g}.
\newblock \bibinfo{title}{Unity Security}.
\newblock
\newblock
\urldef\tempurl%
\url{https://unity.com/security}
\showURL{%
Retrieved December 7, 2026 from \tempurl}


\bibitem[Wen et~al\mbox{.}(2024)]%
        {wen2024keep}
\bibfield{author}{\bibinfo{person}{Elliott Wen}, \bibinfo{person}{Jiaxiang
  Zhou}, \bibinfo{person}{Xiapu Luo}, \bibinfo{person}{Giovanni Russello},
  {and} \bibinfo{person}{Jens Dietrich}.} \bibinfo{year}{2024}\natexlab{}.
\newblock \showarticletitle{Keep Me Updated: An Empirical Study on Embedded
  {JavaScript} Engines in {Android} Apps}. In
  \bibinfo{booktitle}{\emph{Proceedings of the 21st International Conference on
  Mining Software Repositories (MSR '24)}}. \bibinfo{publisher}{ACM},
  \bibinfo{pages}{361--372}.
\newblock
\urldef\tempurl%
\url{https://doi.org/10.1145/3643991.3644901}
\showDOI{\tempurl}


\bibitem[Wu et~al\mbox{.}(2023)]%
        {wu2023libscan}
\bibfield{author}{\bibinfo{person}{Yafei Wu}, \bibinfo{person}{Cong Sun},
  \bibinfo{person}{Dongrui Zeng}, \bibinfo{person}{Gang Tan},
  \bibinfo{person}{Siqi Ma}, {and} \bibinfo{person}{Peicheng Wang}.}
  \bibinfo{year}{2023}\natexlab{}.
\newblock \showarticletitle{{LibScan}: Towards More Precise Third-Party Library
  Identification for {Android} Applications}. In
  \bibinfo{booktitle}{\emph{Proceedings of the 32nd USENIX Security Symposium
  (USENIX Security '23)}}. \bibinfo{publisher}{USENIX Association},
  \bibinfo{pages}{3385--3402}.
\newblock


\bibitem[Xie et~al\mbox{.}(2023)]%
        {xie2023phunter}
\bibfield{author}{\bibinfo{person}{Zifan Xie}, \bibinfo{person}{Ming Wen},
  \bibinfo{person}{Haoxiang Jia}, \bibinfo{person}{Xiaochen Guo},
  \bibinfo{person}{Xiaotong Huang}, \bibinfo{person}{Deqing Zou}, {and}
  \bibinfo{person}{Hai Jin}.} \bibinfo{year}{2023}\natexlab{}.
\newblock \showarticletitle{Precise and Efficient Patch Presence Test for
  {Android} Applications against Code Obfuscation}. In
  \bibinfo{booktitle}{\emph{Proceedings of the 32nd ACM SIGSOFT International
  Symposium on Software Testing and Analysis (ISSTA '23)}}.
  \bibinfo{publisher}{ACM}, \bibinfo{pages}{347--359}.
\newblock
\urldef\tempurl%
\url{https://doi.org/10.1145/3597926.3598061}
\showDOI{\tempurl}


\bibitem[Xu et~al\mbox{.}(2022)]%
        {xu2022insight}
\bibfield{author}{\bibinfo{person}{Meiqiu Xu}, \bibinfo{person}{Ying Wang},
  \bibinfo{person}{Shing-Chi Cheung}, \bibinfo{person}{Hai Yu}, {and}
  \bibinfo{person}{Zhiliang Zhu}.} \bibinfo{year}{2022}\natexlab{}.
\newblock \showarticletitle{Insight: Exploring Cross-Ecosystem Vulnerability
  Impacts}. In \bibinfo{booktitle}{\emph{Proceedings of the 37th IEEE/ACM
  International Conference on Automated Software Engineering (ASE '22)}}.
  \bibinfo{publisher}{ACM}, \bibinfo{pages}{1--13}.
\newblock
\urldef\tempurl%
\url{https://doi.org/10.1145/3551349.3556921}
\showDOI{\tempurl}


\bibitem[Yang et~al\mbox{.}(2025)]%
        {yang2025code}
\bibfield{author}{\bibinfo{person}{Xu Yang}, \bibinfo{person}{Wenhan Zhu},
  \bibinfo{person}{Michael Pacheco}, \bibinfo{person}{Jiayuan Zhou},
  \bibinfo{person}{Shaowei Wang}, \bibinfo{person}{Xing Hu}, {and}
  \bibinfo{person}{Kui Liu}.} \bibinfo{year}{2025}\natexlab{}.
\newblock \showarticletitle{Code Change Intention, Development Artifact, and
  History Vulnerability: Putting Them Together for Vulnerability Fix Detection
  by {LLM}}.
\newblock \bibinfo{journal}{\emph{Proceedings of the ACM on Software
  Engineering}} \bibinfo{volume}{2}, \bibinfo{number}{FSE}
  (\bibinfo{year}{2025}), \bibinfo{pages}{489--510}.
\newblock
\urldef\tempurl%
\url{https://doi.org/10.1145/3715738}
\showDOI{\tempurl}


\bibitem[Yu et~al\mbox{.}(2024)]%
        {yu2024correctness}
\bibfield{author}{\bibinfo{person}{Sheng Yu}, \bibinfo{person}{Wei Song},
  \bibinfo{person}{Xunchao Hu}, {and} \bibinfo{person}{Heng Yin}.}
  \bibinfo{year}{2024}\natexlab{}.
\newblock \showarticletitle{On the Correctness of Metadata-Based {SBOM}
  Generation: A Differential Analysis Approach}. In
  \bibinfo{booktitle}{\emph{Proceedings of the 54th Annual IEEE/IFIP
  International Conference on Dependable Systems and Networks (DSN '24)}}.
  \bibinfo{publisher}{IEEE}, \bibinfo{pages}{29--36}.
\newblock
\urldef\tempurl%
\url{https://doi.org/10.1109/DSN58291.2024.00018}
\showDOI{\tempurl}


\bibitem[Zerouali et~al\mbox{.}(2018)]%
        {zerouali2018empirical}
\bibfield{author}{\bibinfo{person}{Ahmed Zerouali}, \bibinfo{person}{Eleni
  Constantinou}, \bibinfo{person}{Tom Mens}, \bibinfo{person}{Gregorio Robles},
  {and} \bibinfo{person}{Jes{\'u}s Gonz{\'a}lez-Barahona}.}
  \bibinfo{year}{2018}\natexlab{}.
\newblock \showarticletitle{An Empirical Analysis of Technical Lag in npm
  Package Dependencies}. In \bibinfo{booktitle}{\emph{New Opportunities for
  Software Reuse (ICSR '18)}} \emph{(\bibinfo{series}{Lecture Notes in Computer
  Science}, Vol.~\bibinfo{volume}{10826})}. \bibinfo{publisher}{Springer},
  \bibinfo{pages}{95--110}.
\newblock
\urldef\tempurl%
\url{https://doi.org/10.1007/978-3-319-90421-4_6}
\showDOI{\tempurl}


\bibitem[Zhan et~al\mbox{.}(2021)]%
        {zhan2021atvhunter}
\bibfield{author}{\bibinfo{person}{Xian Zhan}, \bibinfo{person}{Lingling Fan},
  \bibinfo{person}{Sen Chen}, \bibinfo{person}{Feng Wu},
  \bibinfo{person}{Tianming Liu}, \bibinfo{person}{Xiapu Luo}, {and}
  \bibinfo{person}{Yang Liu}.} \bibinfo{year}{2021}\natexlab{}.
\newblock \showarticletitle{{ATVHunter}: Reliable Version Detection of
  Third-Party Libraries for Vulnerability Identification in {Android}
  Applications}. In \bibinfo{booktitle}{\emph{Proceedings of the 43rd IEEE/ACM
  International Conference on Software Engineering (ICSE '21)}}.
  \bibinfo{publisher}{IEEE}, \bibinfo{pages}{1695--1707}.
\newblock
\urldef\tempurl%
\url{https://doi.org/10.1109/ICSE43902.2021.00150}
\showDOI{\tempurl}


\bibitem[Zhang and Qian(2018)]%
        {zhang2018fiber}
\bibfield{author}{\bibinfo{person}{Hang Zhang} {and} \bibinfo{person}{Zhiyun
  Qian}.} \bibinfo{year}{2018}\natexlab{}.
\newblock \showarticletitle{Precise and Accurate Patch Presence Test for
  Binaries}. In \bibinfo{booktitle}{\emph{Proceedings of the 27th USENIX
  Security Symposium (USENIX Security '18)}}. \bibinfo{publisher}{USENIX
  Association}, \bibinfo{pages}{887--902}.
\newblock


\bibitem[Zhang et~al\mbox{.}(2019)]%
        {zhang2019libid}
\bibfield{author}{\bibinfo{person}{Jiexin Zhang}, \bibinfo{person}{Alastair~R.
  Beresford}, {and} \bibinfo{person}{Stephan~A. Kollmann}.}
  \bibinfo{year}{2019}\natexlab{}.
\newblock \showarticletitle{{LibID}: Reliable Identification of Obfuscated
  Third-Party {Android} Libraries}. In \bibinfo{booktitle}{\emph{Proceedings of
  the 28th ACM SIGSOFT International Symposium on Software Testing and Analysis
  (ISSTA '19)}}. \bibinfo{publisher}{ACM}, \bibinfo{pages}{55--65}.
\newblock
\urldef\tempurl%
\url{https://doi.org/10.1145/3293882.3330563}
\showDOI{\tempurl}


\bibitem[Zhang et~al\mbox{.}(2023)]%
        {zhang2023mitigating}
\bibfield{author}{\bibinfo{person}{Lyuye Zhang}, \bibinfo{person}{Chengwei
  Liu}, \bibinfo{person}{Sen Chen}, \bibinfo{person}{Zhengzi Xu},
  \bibinfo{person}{Lingling Fan}, \bibinfo{person}{Lida Zhao},
  \bibinfo{person}{Yiran Zhang}, {and} \bibinfo{person}{Yang Liu}.}
  \bibinfo{year}{2023}\natexlab{}.
\newblock \showarticletitle{Mitigating Persistence of Open-Source
  Vulnerabilities in {Maven} Ecosystem}. In
  \bibinfo{booktitle}{\emph{Proceedings of the 38th IEEE/ACM International
  Conference on Automated Software Engineering (ASE '23)}}.
  \bibinfo{publisher}{IEEE}, \bibinfo{pages}{191--203}.
\newblock
\urldef\tempurl%
\url{https://doi.org/10.1109/ASE56229.2023.00058}
\showDOI{\tempurl}


\bibitem[Zhang et~al\mbox{.}(2026)]%
        {zhang2026iceberg}
\bibfield{author}{\bibinfo{person}{Shiyang Zhang}, \bibinfo{person}{Chengwei
  Liu}, \bibinfo{person}{Sen Chen}, \bibinfo{person}{Lyuye Zhang}, {and}
  \bibinfo{person}{Yang Liu}.} \bibinfo{year}{2026}\natexlab{}.
\newblock \showarticletitle{Scratching the Iceberg: Unveiling the Outdated
  Third-Party Native Libraries in {Android} Apps}. In
  \bibinfo{booktitle}{\emph{Proceedings of the 2026 IEEE International
  Conference on Software Analysis, Evolution and Reengineering (SANER '26)}}.
  \bibinfo{publisher}{IEEE}, \bibinfo{pages}{434--444}.
\newblock
\urldef\tempurl%
\url{https://doi.org/10.1109/SANER67736.2026.00054}
\showDOI{\tempurl}


\bibitem[Zhou et~al\mbox{.}(2021)]%
        {zhou2021finding}
\bibfield{author}{\bibinfo{person}{Jiayuan Zhou}, \bibinfo{person}{Michael
  Pacheco}, \bibinfo{person}{Zhiyuan Wan}, \bibinfo{person}{Xin Xia},
  \bibinfo{person}{David Lo}, \bibinfo{person}{Yuan Wang}, {and}
  \bibinfo{person}{Ahmed~E. Hassan}.} \bibinfo{year}{2021}\natexlab{}.
\newblock \showarticletitle{Finding A Needle in a Haystack: Automated Mining of
  Silent Vulnerability Fixes}. In \bibinfo{booktitle}{\emph{Proceedings of the
  36th IEEE/ACM International Conference on Automated Software Engineering (ASE
  '21)}}. \bibinfo{publisher}{IEEE}, \bibinfo{pages}{705--716}.
\newblock
\urldef\tempurl%
\url{https://doi.org/10.1109/ASE51524.2021.9678720}
\showDOI{\tempurl}


\bibitem[Zuo and Lin(2022)]%
        {zuo2022playing}
\bibfield{author}{\bibinfo{person}{Chaoshun Zuo} {and}
  \bibinfo{person}{Zhiqiang Lin}.} \bibinfo{year}{2022}\natexlab{}.
\newblock \showarticletitle{Playing Without Paying: Detecting Vulnerable
  Payment Verification in Native Binaries of {Unity} Mobile Games}. In
  \bibinfo{booktitle}{\emph{Proceedings of the 31st USENIX Security Symposium
  (USENIX Security '22)}}. \bibinfo{publisher}{USENIX Association},
  \bibinfo{pages}{3093--3110}.
\newblock


\end{thebibliography}

\appendix

\section{Open Science}
\label{sec:open-science}

The artifact of this paper contains the source code of GameBOM, all PoCs, and the results for every game in our dataset.
The games and the releases of their dependencies are third-party works, so the artifact does not redistribute their files but identifies each of them by name, version, and hash.
The script of the attack in our case study is not included either, since it could be used against the players of the game.

\section{Ethical Considerations}
\label{sec:ethics}

Our dataset consists of publicly available games.
We run the PoCs on our own machines, on code taken from the games, without launching any game.

The case study is the only place where we exploit a flaw in a running game.
The match that we attacked was hosted and joined by our own players, so the attack affected no other player.
We reported the flaw to the developer of the game.

Our artifact contains the PoCs and names the games in which they find a flaw.
These flaws are already fixed in newer releases of the dependencies, so developers and package publishers can act on this information.

\end{document}